# Microstructure-Engineered High-Energy Cathode Materials from Earth-Abundant Metals

Maciej Moździerz[1,2,X], Tara P. Mishra[3,X], Tucker Holstun[1,2], Gi-Hyeok Lee[4], Shilong Wang[1,2], Zhuohan Li[1], Eunryeol Lee[1,2,5], Livia P. Matte[1,2], Stephanie M. Ribet[3], Colin Ophus[6], Lu Ma[7], Otavio J. Marques[8], Johanna Nelson Weker[8], Wanli Yang[4], Gerbrand Ceder[1,2*]

[1]Lawrence Berkeley National Laboratory, Materials Sciences Division, Berkeley, CA 94720, USA

[2]University of California Berkeley, Department of Materials Science and Engineering, Berkeley, CA, USA

[3]National Center for Electron Microscopy, Molecular Foundry Lawrence Berkeley National Laboratory Berkeley, Berkeley, CA, USA

[4]Lawrence Berkeley National Laboratory, Advanced Light Source, Berkeley, CA, United States

[5]Department of Chemical Engineering, Chungbuk National University, Cheongju, Chungbuk, Republic of Korea

[6]Department of Materials Science and Engineering, Stanford University, Stanford, CA, USA

[7]National Synchrotron Light Source II, Brookhaven National Laboratory, Upton, NY, USA

[8]Stanford Synchrotron Radiation Lightsource, SLAC National Accelerator Laboratory, Menlo Park, CA, USA

[X] These authors contributed equally: Maciej Moździerz, Tara P. Mishra

[*]gceder@berkeley.edu

# Abstract

The design of commercial Li-ion cathodes and high-performance compounds has long been guided by the principle that materials should retain their initial crystal structure, with irreversible structural change viewed as a degradation mechanism to be suppressed. Recent work has begun to challenge this view by identifying materials where structural evolution during cycling is beneficial by in-situ creating complex high-performing microstructures not accessible by direct synthesis. We demonstrate this idea in Li-rich and Mn-rich layered oxides by introducing mobile $Mn^{3+}$ and $Cr^{3+}$ ions that can form suitable microstructures by a fitting electrochemical protocol. Atomic-resolution electron ptychography reveals that the pristine layered material transforms into a nanostructure consisting of a partially disordered layered matrix with local gradation to domains of $LiMn_2O_4$-type spinel ordering, which we term SLX (spinel in layered matrix). The remarkable stability of this microstructure, combined with the reversible three-electron redox provided by Cr, eliminates voltage fade and yields an initial energy density of 843 Wh/kg, retaining >750 Wh/kg after 100 cycles, in a cathode based solely on inexpensive and earth-abundant Mn and Cr. We believe that leveraging structural transformations, rather than suppressing them for mobile ions, offers a general strategy for unlocking high-performance nanostructures in Mn-rich cathodes and beyond.

# Main

Li-ion batteries are central to the ongoing energy transition, with global battery energy storage demand projected to reach 4-10 TWh by 2030[1,2]. Since cathode materials dominate total battery cost[3], the choice of transition metal (TM) chemistry in future cell production is critical. Co/Ni-based cathodes currently offer the highest energy densities, but Co supply is limited, and Ni, despite its larger production, may also become constrained and already contributes significantly to rising $CO_2$ emissions from Li-ion battery production[4]. Among TMs that are redox-active in an appropriate voltage range, only Fe, Mn, and Cr can be produced at sufficient scale[2]. Fe is already used commercially in $LiFePO_4$, but at comparatively lower energy density[5]. Meeting future demand thus requires high-energy cathodes with Mn and/or Cr as the main redox couple. Creating stable cathode materials with Mn and Cr will require a significant change in the paradigm by which Ni and Co-rich cathodes are designed. The lack of mobility of Ni and Co in close-packed oxides at all relevant valence states[6] enables pure topotactic Li intercalation across a large charge/discharge range, even when the delithiated layered structures are metastable with respect to spinel formation at partially delithiated states[7]. In contrast, the high mobility of $Mn^{3+}$, $Mn^{2+}$, and oxidized states of Cr prevents the stable cycling in anything but the spinel structure and other cathode compounds with these ions will show gradual structural evolution. While Cr has been shunned because of the toxicity of $Cr^{6+}$, this has not prevented its deployment in Na systems with $NaCrO_2$ [8], indicating that the toxicity can be managed by closed-loop recycling, which has been mandated now in multiple parts of the world[9].

This effect is best observed in Li-rich Mn-rich layered oxides (LMRs), which are among the most promising next-generation cathodes as they enable high energy density at lower Ni and Co content than commercial $Li(Ni,Mn,Co,Al)O_2$ [10,11]. LMRs suffer from voltage and capacity fade upon cycling, commonly attributed to structural transformation into disordered and/or spinel-type phases[12–23]. LMR research has largely focused on preventing any transformation through electrolyte modification[21,22], pristine structure modification[10,19], surface coatings[24,25], gradient structures[26,27], cation/anion substitution[28,29], and customized formation protocols[30]. These strategies improve performance but add processing complexity and practical materials still contain Ni, though in a reduced amount as compared to NMC cathodes[10,11].

Here, we advocate for the opposite approach, promoting the controlled transformation inherent to all Mn-rich cathodes, driven by the thermodynamic stability towards the spinel arrangement and the mobility of $Mn^{3+}$, as established for $LiMnO_2$ and related systems since the early 2000s[31,32], and more recently for the Mn-rich disordered rocksalt (DRX) cathode family[33–36]. We believe that such deliberate microstructural engineering can enable the use of abundant, but mobile, 3*d* TMs, creating a new class of cathode materials with complex, yet stable nanoscale microstructures. Taking the widely studied $Li_{1.2}Ni^{2+}_{0.2}Mn^{4+}_{0.6}O_2$ composition as a baseline, we replace immobile $Ni^{2+}$ and part of the content of $Mn^{4+}$ with mobile $Cr^{3+}$ and $Mn^{3+}$ to obtain $Li_{1.2}Cr^{3+}_{0.2}Mn^{3+}_{0.2}Mn^{4+}_{0.4}O_2$. This deliberate introduction of mobile ions, rather than letting them form and migrate uncontrollably upon O redox and loss, enables an extensive bulk transformation to a spinel-type arrangement and prevents voltage fade. While $Mn^{3+}$ favors spinel formation, $Cr^{3+}$ is a well-suited mobile co-dopant, offering three-electron $Cr^{3+/6+}$ redox that boosts TM capacity and reduces reliance on O redox, provided its displacements upon cycling remain non-hysteretic, a challenge that has otherwise limited its use in ordered layered oxides[37–39].

We show that this Co/Ni-free, micron-sized material achieves electrochemical performance (256 mAh/g, 843 Wh/kg on $1^{st}$ discharge) approaching state-of-the-art LMRs with a stable average voltage (3.29 V on the $1^{st}$ discharge, 3.31 V on the $100^{th}$). An optimal, fast electrochemical activation procedure triggers the transformation to a saturated state beyond which it does not proceed further, stabilizing the voltage profile and capacity. Synchrotron X-ray diffraction (XRD), atomic-resolution high-angle annular dark-field scanning transmission electron microscopy (HAADF-STEM), and multislice electron ptychography reveal that activation produces ~3 nm spinel-type domains, with an ordered core grading into a disordered spinel-like shell, dispersed in a partially disordered layered matrix. This unique microstructure, which we name SLX (spinel in layered matrix) for short, differs from the disordered spinel and rocksalt phases typically formed during conventional LMR degradation, and we trace this distinction to the interplay between mobile $Mn^{3+}$ and $Cr^{3+}$.

# Initial structure and composition of $Li_{1.2}Cr_{0.2}Mn_{0.6}O_2$

We target a new LMR composition, $Li_{1.2}Cr^{3+}_{0.2}Mn^{3+}_{0.2}Mn^{4+}_{0.4}O_2$ (C20), combining mobile $Mn^{3+}$ and $Cr^{3+}$ in a 1:1 ratio. While $Cr^{3+}$ is highly soluble in layered oxides with either $Mn^{3+}$ [40,41] or $Mn^{4+}$ [37,39,42], mixing between $Mn^{3+}$ and $Mn^{4+}$ has not been reported in as-synthesized layered oxides. In contrast, such mixing is well documented in the spinel structure (e.g., $LiMn_2O_4$)[43]. We leverage the spinel’s ability to mixed $Mn^{3+}/Mn^{4+}$ in a newly developed synthesis route (Supplementary Note 1, Supplementary Fig. 1), involving sol-gel synthesis of a $LiCr^{3+}_{0.5}Mn^{3+}_{0.5}Mn^{4+}O_4$ spinel precursor containing the TMs at the target oxidation states (which also prevents $Cr^{6+}$ impurity formation), followed by reaction with $Li_2CO_3$ in a molten KCl flux to obtain the Li-excess layered compound.

The synchrotron XRD pattern in Fig. 1a confirms successful synthesis of a single-phase layered material (R-3m space group) with 4.1% interlayer cation mixing (Rietveld refinement, Supplementary Tab. 1). Broad peaks in the 1.4 to 1.8 $Å^{-1}$ region are characteristic of $Li_2MnO_3$-type local ordering, also observed in other LMRs[17,44]. The mixed $Li_2MnO_3/LiMO_2$ ordering is further confirmed by atomic resolution HAADF-STEM along the [001] zone axis (Fig. 1b). To verify the target oxidation states and composition, we combined hard X-ray absorption spectroscopy (XAS, Figs. 1c,d) and inductively coupled plasma mass spectrometry (ICP-MS). X-ray absorption near-edge structure (XANES) analysis at the Cr and Mn K-edges, compared with reference standards, confirms $Cr^{3+}$ (Fig. 1c) and mixed $Mn^{3+/4+}$ (Fig. 1d, Supplementary Fig. 2). Together with ICP-MS (measured composition: $Li_{1.209}Cr_{0.191}Mn_{0.599}O_2$), this confirms an average Mn oxidation state close to target (~$Mn^{3.67+}$), supporting successful $Mn^{3+}$ introduction. Electron energy loss spectroscopy (EELS) mapping (plotted as Mn:Cr ratio, Fig. 1e) shows homogeneous Mn and Cr distribution. Scanning electron microscopy with energy dispersive spectroscopy (SEM/EDS) confirms particle-level homogeneity (Supplementary Fig. 3). However, the Mn $L_3/L_2$-edge ratio map derived from EELS (Fig. 1e, Supplementary Fig. 3) reveals slight non-uniformity in the Mn oxidation state at the nanoscale. Small clustered regions of higher (low $L_3/L_2$ ratio) and lower oxidation state (high $L_3/L_2$ ratio) are observed (Supplementary Fig. 4), consistent with the $Li_2MnO_3$-type regions ($Mn^{4+}$-rich) observed in atomic resolution STEM-HAADF (Fig. 1b). As-synthesized C20 consists of monodisperse single crystals, typical of molten-salt synthesis[2,34], with a particle size of ~0.6-1.8 µm (Fig. 1f).

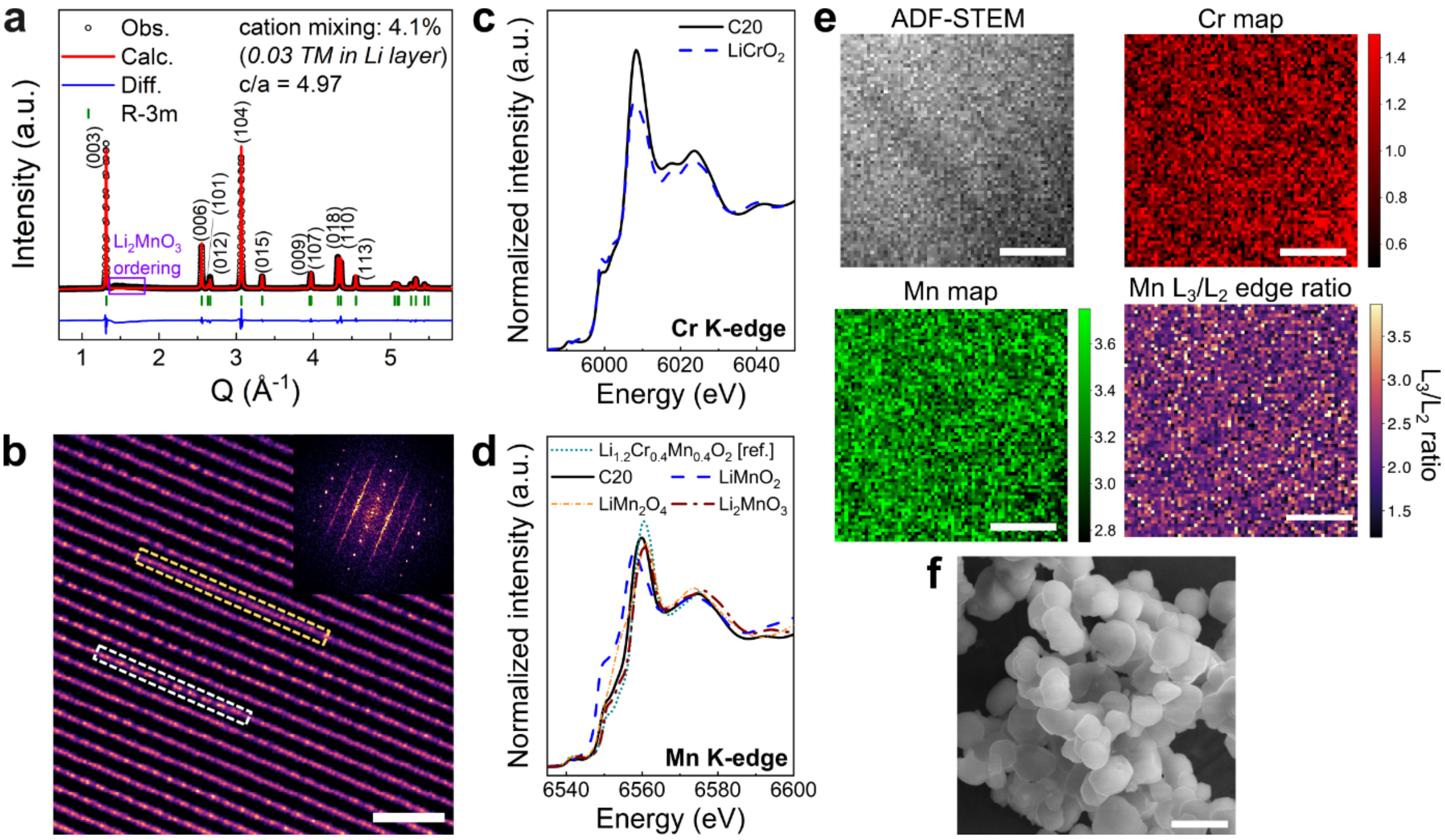

**Figure 1. Structural and compositional characterization of as-synthesized $Li_{1.2}Cr_{0.2}Mn_{0.6}O_2$.** (**a**) Synchrotron XRD pattern of the as-synthesized C20 powder with Rietveld refinement results. The characteristic broad peaks (in the 1.4 to 1.8 $Å^{-1}$ region) marked in purple were assigned to $Li_2MnO_3$-type ordering and were not captured in the refinement. (**b**) HAADF-STEM micrograph along the [001] zone axis highlighting $Li_2MnO_3$-type (white colored dashed box) and $LiMO_2$-type domains (yellow colored dashed box). The scale bar corresponds to 2 nm. Inset shows corresponding Fourier transform. (**c,d**) XANES spectra from hard XAS of the as-synthesized C20 powder at the Cr K-edge (**c**) and Mn K-edge (**d**). $Li_{1.2}Cr_{0.4}Mn_{0.4}O_2$ reference spectrum in (**d**) was taken from ref. [37]. The 1st derivative plot for the Mn K-edge is shown in Supplementary Fig. 2. (**e**) EELS Cr and Mn maps plotted as a ratio Mn to Cr and mapping of the Mn $L_3/L_2$-edge intensity ratio. The white bars denote a scale bar of 50 nm. (**f**) SEM image of the as-synthesized C20 powder. The scale bar corresponds to 2 µm.

## Electrochemically activated transformation of LMR

To investigate how mobile ions affect the electrochemical properties of LMRs, we compare the newly synthesized C20 with a representative conventional compound, $Li_{1.2}Ni_{0.2}Mn_{0.6}O_2$ (N20), synthesized via the same route and tested under similar conditions (uncoated, same electrolyte, etc., Supplementary Fig. 5, Supplementary Tab. 2). The N20 sample is solely used as a reference and may not represent the best achieved performance in this composition. Figs. 2a,b show galvanostatic charge-discharge tests in half-cells vs. metallic Li. The voltage profile of pristine C20 evolves upon cycling, with new plateaus forming and capacity and energy density increasing over the initial 50 cycles, suggesting ongoing structural transformation (Fig. 2a). In contrast, N20 delivers a high initial capacity of 245 mAh/g but exhibits capacity and voltage fade (Fig. 2b), matching previous reports of Ni-based LMRs[17,23].

To accelerate the evolution of C20 and reach a stable voltage profile, we applied a pulsing protocol (cycling in a confined voltage window with voltage holds, Fig. 2c). The protocol was adapted from Mn-rich DRX cathodes, which transform upon cycling to a spinel-like δ-phase[34]. Fig. 2c shows gradual flattening of charge/discharge curves from the initially sloping, layered-type voltage profile. The protocol takes ~5 days (Fig. 2c) instead of weeks of regular constant current cycling (Fig. 2a), and we did not yet attempt any optimization of the pulsing protocol to minimize its total time. Applying the same protocol to N20 only accelerates its fade (Supplementary Fig. 6).

Voltage profiles after pulsing are presented in Fig. 2d. Transformed C20 delivers significantly higher capacity and energy density (256 mAh/g, 843 Wh/kg) than in the pristine state (190 mAh/g, 682 Wh/kg). New pseudo-plateaus centered near 3.1 and 4.0 V on discharge clearly emerge, as illustrated in the dQ/dV plot (Fig. 2e). In addition to accessing more $Li^+$, the lower overpotential throughout most of the plateaus of the transformed sample as compared to the pristine one indicates overall improved kinetics (galvanostatic intermittent titration technique, GITT, Supplementary Note 2, Supplementary Fig. 7). Unlike conventional LMRs, transformed C20 shows no voltage fade or further profile evolution (average voltage in Fig. 2f, normalized voltage profiles in Supplementary Fig. 8a), and delivers good capacity retention of 89% after 100 cycles (Fig. 2f). To our knowledge (Supplementary Tab. 3), no Co/Ni-free cathode with unmodified micron-sized particles has previously demonstrated a comparable combination of high energy density (843 Wh $kg^{-1}$ initially; 756 Wh $kg^{-1}$ after 100 cycles without voltage fade) and cycling stability (89% capacity retention). The rate capability of transformed C20 is comparable to Ni-based LMR cathodes[45,46], while the capacity retention under higher currents is slightly improved (Supplementary Figs. 8b,c, e.g., ~95% retention at 100 mA/g).

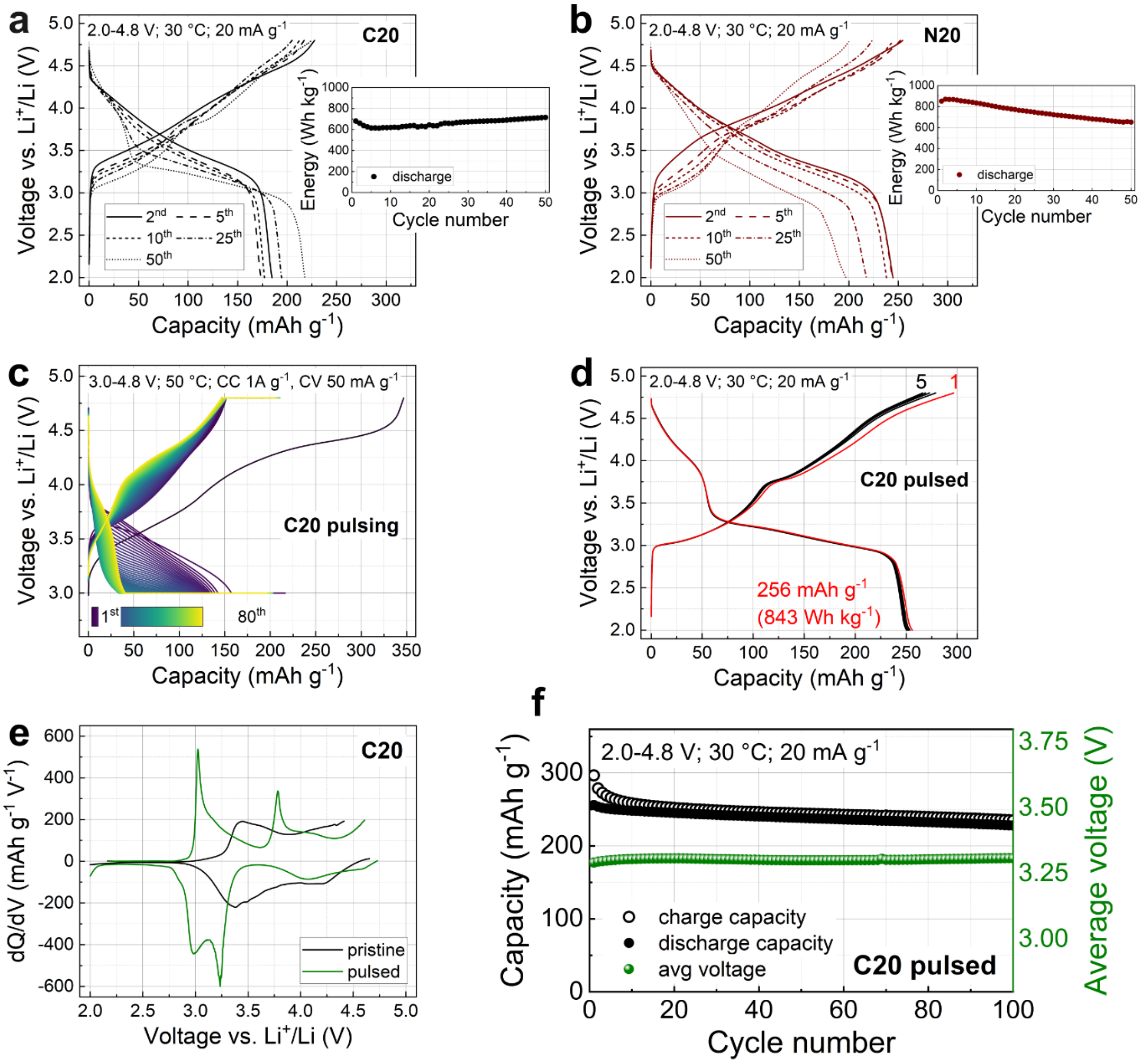

**Figure 2. Electrochemical performance of new $Li_{1.2}Cr_{0.2}Mn_{0.6}O_2$ and conventional $Li_{1.2}Ni_{0.2}Mn_{0.6}O_2$ LMRs.** (**a,b**) Voltage profiles and discharge energy retention between 2.0 and 4.8 V at 20 mA $g^{-1}$ and 30 °C of C20 (**a**) and N20 (**b**) synthesized via the same method. (**c**) Transformation protocol applied to C20 with the $1^{st}$ charge to 4.8 V at 20 mA $g^{-1}$ and subsequent cycling in a confined voltage window (3.0-4.8 V) in the constant current mode (CC, 1 A $g^{-1}$) followed by the constant voltage mode (CV, down to 50 mA $g^{-1}$) at 50 °C. (**d**) Voltage profiles of C20 after the transformation protocol between 2.0 and 4.8 V at 20 mA $g^{-1}$ and 30 °C. (**e**) dQ/dV plots for C20 before (pristine) and after (transformed) applying the transformation

protocol. (**f**) Cycling performance and average voltage of the transformed C20 between 2.0 and 4.8 V at 20 mA $g^{-1}$ at 30 °C.

## Atomic scale structural differences of the pristine and post-transformed C20 cathode

To understand the significant changes in the electrochemical properties of C20 upon cycling, we measured the synchrotron XRD pattern after the pulsing protocol (Fig. 3a), which differs significantly from that of the pristine sample (Fig. 1a). The (101)/(012) and (018)/(110) peaks of the R-3m layered structure can no longer be resolved, and the relative intensity of some peaks has changed, most notably between reflections at 1.3 and 3.1 $Å^{-1}$. We also observe very broad features overlapping with some of the sharp peaks, the most intense centered at 1.3 $Å^{-1}$. To guide the analysis and refinement of this complex XRD pattern, we turn to atomic-resolution HAADF-STEM and multislice electron ptychography reconstruction.

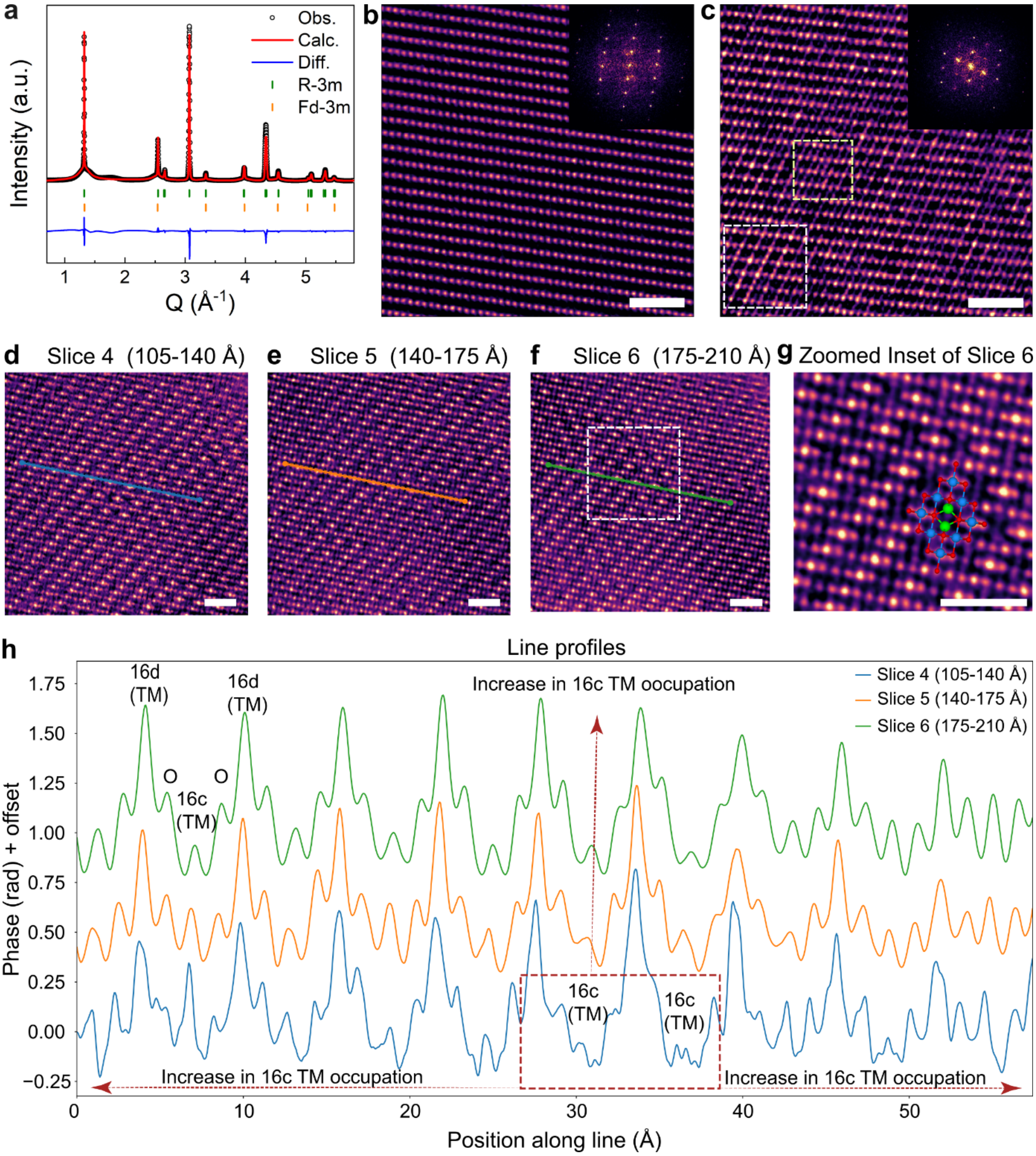

a
Intensity (a.u.)
Q (Å⁻¹)
1 2 3 4 5
Obs.
Calc.
Diff.
R-3m
Fd-3m
b
c
d Slice 4 (105-140 Å)
e Slice 5 (140-175 Å)
f Slice 6 (175-210 Å)
g Zoomed Inset of Slice 6
h
Line profiles
Phase (rad) + offset
1.75
1.50
1.25
1.00
0.75
0.50
0.25
0.00
−0.25
0 10 20 30 40 50
Position along line (Å)
Slice 4 (105-140 Å)
Slice 5 (140-175 Å)
Slice 6 (175-210 Å)
16d (TM)
16d (TM)
O
O
16c (TM)
Increase in 16c TM oocupation
16c (TM)
16c (TM)
Increase in 16c TM occupation
Increase in 16c TM occupation

**Figure 3. Structural characterization of transformed $Li_{1.2}Cr_{0.2}Mn_{0.6}O_2$.** (**a**) Synchrotron XRD pattern of the C20 cathode after the pulsing protocol and subsequent charging to 3.5 V, with Rietveld refinement. (**b,c**) HAADF-STEM images acquired along the [110] zone axis of the (**b**) pristine and (**c**) pulsed-and-charged C20 cathode. Coexisting spinel and disordered layered regions are delineated by white and yellow dashed boxes, respectively. Insets show corresponding Fourier transforms. (**d-f**) Selected reconstructed multislice electron ptychography slices: slice 4 (**d**), slice 5 (**e**), and slice 6 (**f**). (**g**) Magnified view of the ptychographic phase object from the spinel region boxed in **f**, overlaid with the $LiMn_2O_4$ spinel atomic model, where the blue atoms represent Mn, green represent Li, and the red atoms represent O. (**h**) Line profiles taken along the lines marked in **d-f**, resolving the distinct lattice sites. The dashed box highlights the absence of TMs in the 16c sites in slice 4 and their progressive filling both laterally and along the beam-propagation direction. Scale bars, 2 nm (**b,c**); 1 nm (**d-g**).

The HAADF-STEM micrographs show the transformation of pristine layered C20 (Fig. 3b) into a nanostructure of partially disordered (PD) layered regions (Fig. 3c, dashed yellow box) with pockets of spinel regions (Fig. 3c, dashed white box). Note that the $Li_2MnO_3$-type local ordering in pristine C20 would only be visible along the [001] zone axis (Fig. 1b), not along the [110] zone axis (Fig. 3b).

To complement HAADF-STEM with depth-resolved and light-element-sensitive information, we applied mixed-state multislice electron ptychography, which reconstructs the specimen as a stack of slices along the beam direction at deep sub-ångström lateral resolution[47,48], and has recently been used to image Li ions and Li vacancies in oxide cathodes[49–51]. Reconstructions with a 3.5 nm slice thickness (Figs. 3d-g) and projected mixed-state ptychography (Supplementary Fig. 9) confirm the nanostructure observed by HAADF-STEM. The complete three-dimensional multislice electron ptychography reconstruction is shown in Supplementary Video 1, with selected slices in Fig. 3d-f, revealing two distinct regions: a spinel region (white box, panel f) and a partially disordered layered matrix region (outside of the white box, panel f). In the zoomed spinel region (Fig. 3g), faint signals from Li ions occupying tetrahedral 8a sites become visible, also highlighted in the line profile in panel h and Supplementary Fig. 9. The reconstructed slices further show that the spinel domains possess an ordered core, evidenced by the absence of intensity at the 16c sites (marked in the line profile of slice 4, Fig. 3h). Moving outward from this core, both along the beam direction (slices 5 and 6, Fig. 3h) and laterally within each slice, the intensity at the 16c sites increases, indicating their progressive occupation by TMs. Therefore, the spinel domains adopt a three-dimensional core-shell morphology, with an ordered spinel core ($LiMn_2O_4$-type) enclosed by a disordered, spinel-like shell that gradually merges into the surrounding disordered layered matrix, a microstructure we refer to as SLX (spinel in layered matrix).

Guided by these STEM findings, we employ a two-phase Rietveld refinement model (Fig. 3a) representing both the sharp and broad peaks (additional details in Supplementary Note 3, Supplementary Tab. 4). The sharp peaks correspond to a layered phase (R-3m space group) with a large coherence length. Changes in relative peak intensity and peak overlap compared to the pristine C20 are modeled by interlayer cation mixing, calculated to be 29.6% ($3b_{\text{TM_occupancy}}/3a_{\text{TM_occupancy}}$). The broad features are refined as spinel domains with a short coherence length (Fd-3m space group, domain size of 3.1 nm). While the low intensity and broadness of the spinel peaks complicate atomic occupancy refinement, the detected trends match the STEM observations, with TMs preferentially occupying 16d over 16c octahedral sites and no evidence of tetrahedral TM occupancy, consistent with a $LiMn_2O_4$-type spinel.

Similar selective peak broadening has been observed for transformed δ-DRX cathodes[33,34]. However, δ-DRXs form exclusively spinel nanodomains separated by antiphase boundaries that together retain the original, large coherence length of the rocksalt[34]. This significantly differs from the gradual transition from the ordered spinel core to the partially disordered layered matrix seen in SLX. Therefore, while a single-phase spinel model is appropriate for δ-DRX, transformed C20 requires two-phase refinement to reflect the STEM observations.

## Redox mechanism of the transformed material

We study the redox mechanism in transformed C20 (Fig. 4) and compare it to the pristine layered material (Supplementary Note 4, Supplementary Figs. 10, 11), using ex-situ hard XAS and soft X-ray mapping of resonant inelastic X-ray scattering (mRIXS). Figs. 4b,c show Cr and Mn K-edge XANES for the states of charge marked in Fig. 4a.

For Cr (Figs. 4b,d), the pre-edge peak intensity related to $1s \rightarrow 3d$ transitions is a better indicator of oxidation state changes than the edge energy[37,38], and was quantified relative to the $CrO_3$ standard (100% $Cr^{6+}$, Fig. 4d). The active redox couple in transformed C20 is $Cr^{3+/6+}$, with no clear intermediate $Cr^{4+}$ state, since the pre-edge ratio rises directly from 0.12 (100% $Cr^{3+}$) to 0.36 at 3.0 V on discharge (0.29 on charge), well above the 0.14 measured for the $CrO_2$ standard. Upon oxidation to 6+, Cr migrates from octahedral to tetrahedral sites, as confirmed by our extended X-ray absorption fine structure (EXAFS) analysis (Supplementary Note 4, Supplementary Fig. 11) and consistent with previous reports[37–39]. Most Cr is oxidized to 6+ at 4.8 V and fully reduced to 3+ at 2.0 V. Comparing pre-edge ratios at matching voltages between charge and discharge indicates hysteresis only in the intermediate range (3.0-3.5 V). This high reversibility contrasts with previous reports on Cr-based oxides, which show substantial Cr redox and migration hysteresis[37–39]. In fact, similarly hysteretic behavior does appear in the $1^{st}$ discharge of pristine C20, where residual $Cr^{6+}$ persists at 2.0 V, producing a characteristic plateau below 2.0 V, with full reduction to $Cr^{3+}$ only reached at 1.5 V (Supplementary Note 4, Supplementary Figs. 10, 11).

For Mn (Figs. 4c,e), the K-edge tracks oxidation state changes but does not directly probe $3d$ valence states. We therefore used it to follow the Mn oxidation state qualitatively (Fig. 4e). To quantify the average Mn valence at fully charged and discharged states, we measured mRIXS at the Mn $L_3$-edge and derived inverse partial fluorescence yield (iPFY) spectra (Supplementary Fig. 12). Mn remains between 3+ and 4+ throughout. Below 3.0 V, the valence drops below the pristine 3.67+ average, reaching ~3.36+ at 2.0 V, indicating either greater lithiation than in the pristine state or compensation for irreversibility in Cr or O redox. Edge energies are similar between charge and discharge at each voltage, except for a slight deviation at 3.5 V, indicating largely non-hysteretic redox.

Both Mn and Cr remain active throughout the entire voltage window, including between 4.5 and 4.8 V, with neither couple dominating any specific region. This is unusual since TM redox in typical Mn- and/or Cr-based cathodes does not extend to such high voltages, where charge compensation is instead dominated by O redox[22,38,52]. The measured discharge capacity of 256 mAh/g matches exactly the theoretical TM redox capacity for full oxidation to $Cr^{6+}$ and $Mn^{4+}$. However, XAS shows that both remain slightly below full oxidation at the top of charge, so we expect the remainder to be attributed to O redox, probed via O K-edge mRIXS (Supplementary Fig. 13). Integrated RIXS cuts around 531 eV excitation energy (Fig. 4f) show a peak at ca. 523.7 eV for the fully charged samples, assigned to oxidized O. Overlapping spectra between the $1^{st}$ and $2^{nd}$ charges, and between pristine C20 and the fully discharged state, indicate good O redox reversibility. We note that this characteristic peak in C20 is weaker and more stable between cycles than in Ni-based LMRs[22,53], consistent with the greater utilization of TM redox capacity enabled by three-electron Cr redox. Still, given different compositions and transformed structures, cross-system O redox quantification should be treated with caution.

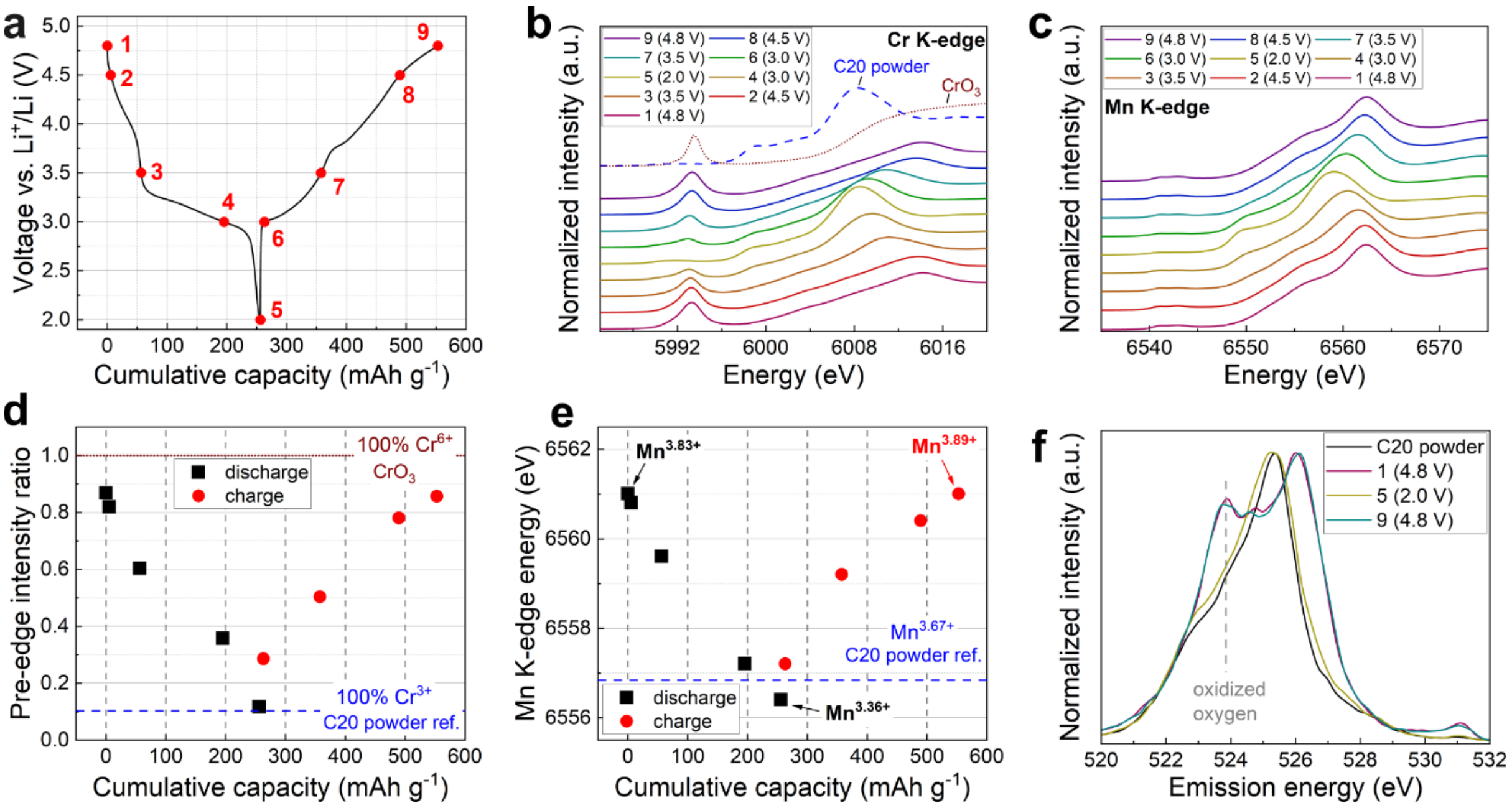

**Figure 4. Redox mechanism of the transformed $Li_{1.2}Cr_{0.2}Mn_{0.6}O_2$ cathode.** (**a**) First cycle voltage profile with marked points at which ex-situ measurements were conducted. (**b,c**) XANES spectra at the Cr K-edge (**b**) and Mn K-edge (**c**) measured at different voltages marked in (**a**). (**d**) Pre-edge peak intensity (ca. 5993 eV) ratio derived from Cr K-edge XANES spectra (**b**) and normalized by the intensity of the $CrO_3$ standard. (**e**) Mn K-edge energy derived from the $1^{st}$ derivative maximum peak position of Mn K-edge XANES spectra in (**c**). The average Mn oxidation states at the top of charge and bottom of discharge were estimated based on the linear combination fitting of mRIXS-iPFY spectra (Supplementary Fig. 12). (**f**) Integrated RIXS cuts around 531 eV excitation energy measured at different voltages marked in (**a**). The peak at the emission energy of ca. 523.7 eV is characteristic of oxidized oxygen.

## $Mn^{3+}/Cr^{3+}$ interplay and transformation mechanism

To investigate whether the nature of the mobile ion affects the extent and mechanism of transformation to SLX, we synthesized a series of compounds with fixed Li excess and $Mn^{4+}$ content but varying $Cr^{3+}/Mn^{3+}$ ratio, $Li_{1.2}Cr_xMn_{0.8-x}O_2$ (x = 0.05-0.35, C5-C35, Figs. 5a,b,

Supplementary Fig. 14). For C5 and C10, the cations segregate into separate phases ($LiCrO_2$, $LiMnO_2$, and $Li_2MnO_3$, Supplementary Fig. 14b), indicating that $Cr^{3+}$ appears to mediate the solubility of $Mn^{3+}$ and $Mn^{4+}$. All samples with $x \geq 0.15$ are single-phase layered compounds with $Li_2MnO_3$-type superstructure peaks (Figs. 1a,b, 5a,b), whose intensity decreases with higher Cr content (Fig. 5b). Additional peaks in the 1.4-1.8 $Å^{-1}$ region appear in C15 and C20 beyond those typical of the $Li_2MnO_3$-type superstructure in LMRs, suggesting possibly more complex local ordering. Rietveld refinement results are shown in Supplementary Fig. 15 and Supplementary Tab. 5. Introducing $Mn^{3+}$ into the system increases interlayer cation mixing, ranging from 0% in C35 to 6.9% in C15 (Supplementary Fig. 14c). All samples share similar particle size and morphology (Supplementary Fig. 16).

The $1^{st}$ discharge capacity after the pulsing protocol varies significantly with composition, ranging from 274 mAh/g for C15 to 151 mAh/g for C35 (Fig. 5c). With increasing Cr content, the voltage profile flattens (dQ/dV peak sharpness, Fig. 5d) and the discharge capacity decreases, while the retained capacity after 100 cycles follows the opposite trend, reaching 78%, 89%, 102%, 120%, and 116% for C15-C35, respectively (Fig. 5e). Values above 100% suggest some samples continue to transform after the pulsing protocol.

To understand why the extent of the transformation to SLX varies with the $Cr^{3+}/Mn^{3+}$ ratio, we measured mRIXS at the Cr $L_3$-edge (Fig. 5f), Mn $L_3$-edge (Fig. 5g), and O K-edge (Supplementary Fig. 17a) for C20 (extensive transformation) and C35 (least transformed) at selected stages of the activation protocol. Examining characteristic $Cr^{6+}$ features at 3.0 and 4.8 V during the $80^{th}$ pulse (Fig. 5f), we find that Cr is oxidized to a similar extent in both materials, but reduction back to 3+ is less complete in C35 at 3.0 V. The $Mn^{3+/4+}$ redox activity is likewise lower in C35 (Fig. 5g), as is O oxidation (Supplementary Fig. 17a and O redox peak in Fig. 5d). Notably, the oxidized O feature intensity in C20 is unchanged between the $1^{st}$ and last pulse, indicating no O loss during the activation protocol (Supplementary Fig. 17b), unlike the behavior of conventional LMRs upon cycling[22,53].

Knowing that the fully transformed SLX structure of C20 (Fig. 3) has both Mn and Cr redox activity throughout the voltage range followed by a small amount of O redox activity (Fig. 4), we assign the dQ/dV peaks (Fig. 5d) from high to low voltage to: (1) O redox, (2) Li (de)insertion into tetrahedral sites, (3) Li (de)insertion into octahedral sites in partially disordered (PD) layered regions, (4) Li (de)insertion into octahedral sites in spinel regions, and (5) Li (de)insertion into tetrahedral spinel sites face-sharing with occupied octahedral sites[33]. The diminishing O redox dQ/dV peak (Fig. 5d) with increasing $Cr^{3+}/Mn^{3+}$ ratio suggests reduced reliance on O redox, consistent with the availability of three-electron Cr redox for charge compensation. However, increasing $Cr^{3+}/Mn^{3+}$ ratio also weakens the transformation to SLX, reflected in broader, less intense spinel-related dQ/dV peaks and lower capacity.

This analysis reveals a fundamental tradeoff in the $Li_{1.2}Cr_xMn_{0.8-x}O_2$ system: more $Mn^{3+}$ drives more extensive transformation to SLX, reaching an initial energy density as high as 876 Wh/kg (274 mAh/g) for the highest-$Mn^{3+}$ composition (C15), but at the cost of cycle life. C25 stands out as a compromise, retaining 214 mAh/g (708 Wh/kg) after 100 cycles (102% retention). We ascribe the poorer capacity retention in $Mn^{3+}$-rich compositions to greater O redox activity, possibly from the $Li_2MnO_3$ regions. We further speculate that stronger Jahn-Teller distortion at the bottom of discharge and a low-voltage, overlithiation-related tail, both consequences of higher $Mn^{3+}$ content, may also contribute by inducing local strain and lowering the $Li^+$ diffusivity at the end of discharge (GITT analysis in Supplementary Note 2, Supplementary Fig. 7). Cr-rich materials (e.g., C35) do not reach the fully transformed SLX structure after pulsing down to 3.0 V, instead requiring low-current cycling over a wider voltage range over weeks rather than days. This reflects lower cation mobility from reduced $Mn^{3+}$ content together with poorer Cr redox reversibility, similar to the related ordered compound $Li_{1.2}Cr_{0.4}Mn_{0.4}O_2$, which does not undergo extensive structural transformation and shows hysteresis in the Cr redox due to its collective migration[37,39]. Because interlayer cation mixing is known to disrupt this collective migration[37,38], we speculate that the mixing present in the pristine structure (Supplementary Fig. 14c), together with Cr dilution, improves Cr redox reversibility.

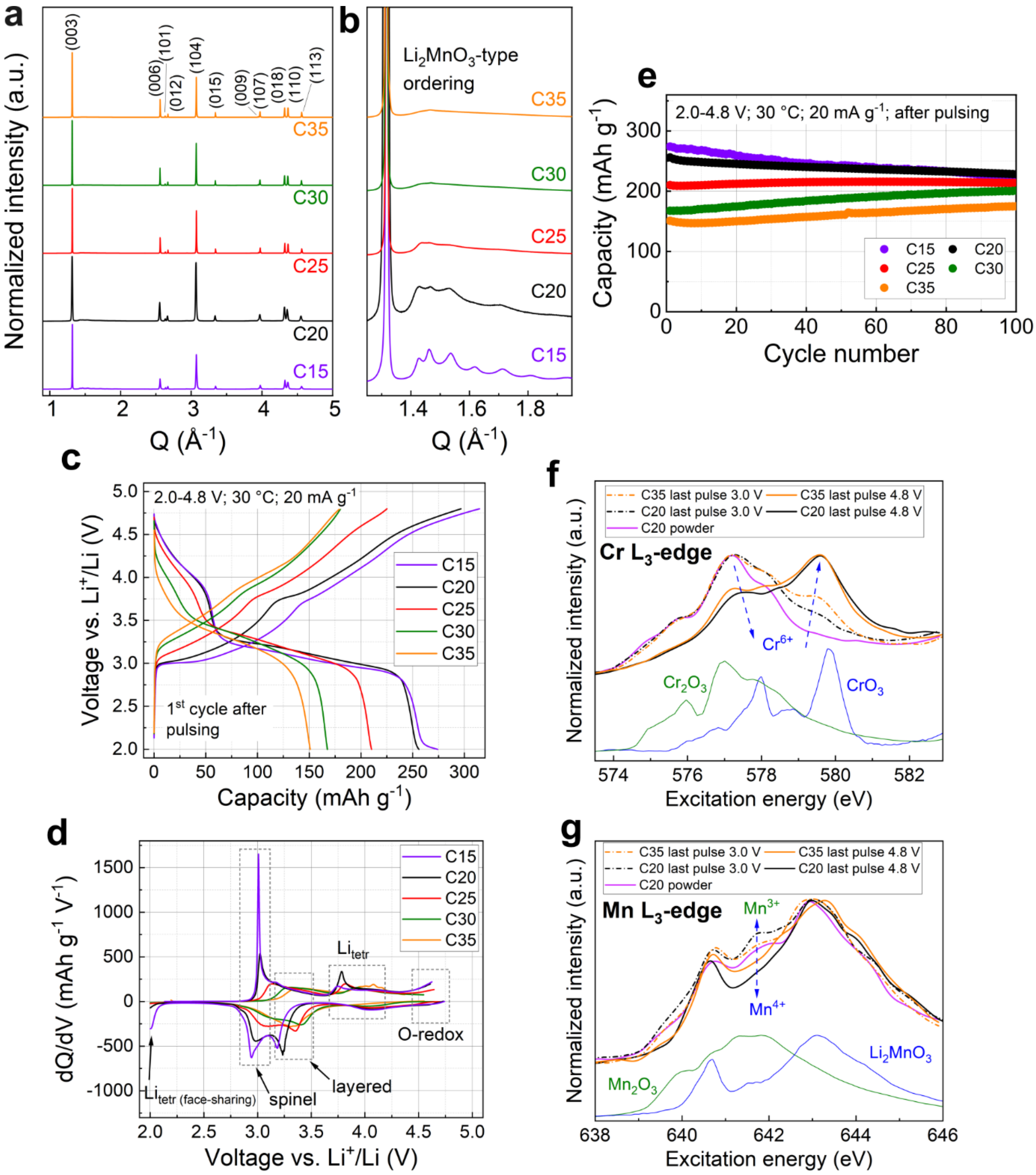

**Figure 5. $Li_{1.2}Cr_xMn_{0.8-x}O_2$ series and redox activity during transformation.** (**a,b**) Synchrotron XRD patterns for the $Li_{1.2}Cr_xMn_{0.8-x}O_2$ (x = 0.15-0.35) series with a magnified 1.25-1.95 $Å^{-1}$ region showing the $Li_2MnO_3$-type ordering peaks. Miller indices correspond to the layered phase (R-3m space group). (**c,d**) Voltage profiles between 2.0 and 4.8 V at 20 mA $g^{-1}$ and 30 °C for materials with different Cr content after applying the pulsing protocol (**c**) and the corresponding dQ/dV plots (**d**). (**e**) Cycling performance measured at 30 °C. (**f,g**) The mRIXS-iPFY spectra at the Cr $L_3$-edge (**f**) and Mn $L_3$-edge (**g**) for selected ex-situ samples during the pulsing protocol.

## Discussion

A few recent reports have started to show that interesting nano/microstructures, inaccessible through direct synthesis, can be achieved via in-situ electrochemical transformation[33,34,36]. While this strategy remains novel in energy storage, it has long dominated the development of high-performance alloys and steels, where microstructures containing mixtures or inclusions of stable and metastable phases are prepared by a combination of deformation (the mechanical equivalent of cycling) and thermal treatments[54–56]. Here, we argue for pursuing this strategy more deliberately, extending alloy-inspired microstructure engineering as a general design approach for batteries. Instead of suppressing structural evolution during cycling as mere degradation, we exploit it through compositional design and a tailored electrochemical protocol to access otherwise unreachable microstructures. From a practical standpoint, such a structure must reach a stable, saturated state to be useful, rather than continuing to evolve upon further cycling. To demonstrate this strategy, we selected the LMR system, notorious for undergoing structural changes upon cycling, detrimental to its cycle life[13,14,17].

We experimentally realize this concept by introducing mobile $Mn^{3+}$ and $Cr^{3+}$ ions into the LMR structure to promote the transformation. While $Cr^{3+}$ is soluble in both $LiMn^{3+}_{1-x}Cr^{3+}_xO_2$ [40,41] and $Li_{(4-x)/3}Mn^{4+}_{(2-2x)/3}Cr^{3+}_{x}O_2$ [37,39,42], $Mn^{3+}$ incorporation is notable, as there are no substantiated reports of $Mn^{3+/4+}$ mixing in as-synthesized layered oxides. A sufficient amount of $Cr^{3+}$ ($x \geq 0.15$) proved necessary to obtain new single-phase LMRs (Figs. 5a,b). The improved phase stability upon $Cr^{3+}$ addition is supported by our density functional theory (DFT) calculations, showing that $Cr^{3+}$ substitution lowers the energy above the convex hull of the mixed $Mn^{3+}/Mn^{4+}$ compositions (Supplementary Note 5 and Supplementary Fig. 18). The incompatibility of $Mn^{3+}$ and $Mn^{4+}$ is reflected in a slightly inhomogeneous distribution of Mn oxidation states in C20 (Fig. 1e) and a stronger $Li_2MnO_3$-type ordering signal in XRD as the $Mn^{3+}$ content increases (Figs. 5a,b), as well as in literature-reported phase diagrams showing immiscibility between $LiMnO_2$ and $Li_2MnO_3$[57].

The compound studied in detail, C20, was found to evolve structurally upon electrochemical activation so as to flatten the voltage profile producing pseudo-plateaus at ~4 V and ~3 V (Fig. 2). Advanced TEM (Fig. 3) shows that the initially ordered layered structure (R-3m, 4.1% cation mixing) transforms into the SLX microstructure containing a PD layered matrix (R-3m, 29.6% cation mixing, long coherence length) and ~3 nm nanostructured domains with ordered spinel cores (Fd-3m, $LiMn_2O_4$-type) that gradually transition into the matrix. Such a smooth transition is possible because all microstructural components (PD layered and spinel) share a common oxygen lattice and differ only in their cation ordering.

We hypothesize that $Mn^{3+}$-rich regions (Figs. 1b,e) in the pristine material facilitate the local rearrangement into spinel. $Mn^{3+}$, readily available at intermediate voltages in C20 (Fig. 5g), becomes mobile via disproportionation, migrating between octahedral sites through an intermediate tetrahedral $Mn^{2+}$ state[33,58]. For the transformation to proceed, Cr must also migrate, but its mobility mechanism differs markedly from that of $Mn^{3+}$. $Cr^{3+}$ is a highly stable octahedral ion being iso-electric to $Mn^{4+}$. At high voltage Cr oxidizes to 6+ at which it migrates to tetrahedral sites (4.8 V, Fig. 5f). When it reduces back it may go to a different octahedral site than that from which it came, thereby creating mobility. But high Cr content is associated with Cr redox hysteresis[37–39] so that full reduction (and hence mobility) may not occur. This is illustrated by C35, which, along with lower $Mn^{3+}$ content, exhibits poorer Cr redox reversibility and does not reach the fully transformed SLX structure after pulsing (Figs. 5c-g). Similarly, limiting the C20 activation protocol to a lower voltage cutoff (4.5 V instead of 4.8 V, and hence less extensive Cr oxidation) leaves the transformation only partially complete (Supplementary Note 6, Supplementary Tab. 6, Supplementary Figs. 19, 20). The proposed interpretation is supported by analogy to known systems, as $Mn^{3+}$-$Cr^{3+}$-rich compounds transform to spinel (e.g., $LiMn_{0.85}Cr_{0.15}O_2$ [41]), while Li-rich $Cr^{3+}$-$Mn^{4+}$ compounds remain layered (e.g., $Li_{1.2}Cr_{0.4}Mn_{0.4}O_2$ [37,42]). Therefore, incorporating $Cr^{3+}$, $Mn^{3+}$, and $Mn^{4+}$ all together is the key to reaching the unique microstructure shown in this work.

Pristine layered C20 retains $Cr^{6+}$ at 2.0 V and shows a characteristic low-voltage plateau at ~1.6 V (Supplementary Fig. 10). Upon transformation, $Cr^{3+/6+}$ redox becomes reversible and non-hysteretic (Figs. 4b,d), which we attribute to the partial disorder, based on previous reports[37,38]. In the SLX structure, the spinel nanodomains are distributed throughout the bulk, with ordered $LiMn_2O_4$-type cores, unlike conventional LMRs, where disordered spinel and rocksalt, often surface-segregated, deteriorate electrochemical performance[12–17]. This combination of non-hysteretic Cr redox and more extensive, beneficial spinel transformation explains the capacity increase in C20 over the 2.0-4.8 V range (Figs. 2a,d, 256 mAh/g vs. 190 mAh/g in the pristine state). Good capacity retention and no voltage fade upon subsequent cycling (Figs. 2f, Supplementary Fig. 8a) are consistent with reaching a stable, saturated structure.

More broadly, deliberate $Mn^{3+}$ introduction combined with fast electrochemical activation represents a facile strategy applicable to Mn-rich cathodes generally. It may explain previously unresolved reports of anomalous capacity growth and voltage profile evolution in conventional

Ni-based LMRs[59,60], which may contain $Mn^{3+}$ in addition to $Mn^{4+}$, although the presence of $Mn^{3+}$ has not been directly proven.

While the stable specific energy achieved in the SLX cathode material may be the highest of any Ni and Co-free cathode, we expect that, as with all novel cathode materials, the compound will go through the many improvement cycles that cathodes typically go through, such as coatings, electrolyte modifications, and full-cell optimization. Nonetheless, we believe that the controlled microstructural design through a combination of judicious chemistry choice and activation protocol, holds the future to the use of earth-abundant 3*d* metals in Li-ion batteries.

# Methods

## Synthesis

The series of $Li_{1.2}Cr_xMn_{0.8-x}O_2$ (x = 0.05, 0.10, 0.15, 0.20, 0.25, 0.30, 0.35) oxides was synthesized through a molten-salt-assisted solid-state reaction of custom-made spinel precursors and a Li source. The spinel precursors were synthesized using a citric-acid-assisted sol-gel route, with the target $Cr^{3+}$ : $Mn^{3+}$ : $Mn^{4+}$ ratio set to match each composition: $LiCr^{3+}_{0.125}Mn^{3+}_{0.875}Mn^{4+}O_4$, $LiCr^{3+}_{0.25}Mn^{3+}_{0.75}Mn^{4+}O_4$, $LiCr^{3+}_{0.375}Mn^{3+}_{0.625}Mn^{4+}O_4$, $LiCr^{3+}_{0.5}Mn^{3+}_{0.5}Mn^{4+}O_4$, $LiCr^{3+}_{0.625}Mn^{3+}_{0.375}Mn^{4+}O_4$, $LiCr^{3+}_{0.75}Mn^{3+}_{0.25}Mn^{4+}O_4$, and $LiCr^{3+}_{0.875}Mn^{3+}_{0.125}Mn^{4+}O_4$, for x = 0.05, 0.10, 0.15, 0.20, 0.25, 0.30, 0.35, respectively. In a typical process, $CH_3COOLi·2H_2O$ (Sigma Aldrich, 95%), $(CH_3COO)_2Mn·4H_2O$ (Sigma Aldrich, 99%), and $Cr(NO_3)_3·9H_2O$ (Sigma Aldrich, 99%) precursors, together with citric acid (Sigma Aldrich, 99.5%, transition metal : citric acid ratio of 1:2), were weighed in a stoichiometric ratio and dissolved in deionized water at 60 °C while stirring on a hot plate. After obtaining a clear solution, the temperature was increased to 90 °C for 12 h to evaporate the solvent and promote gelation. The obtained gel was dried at 300 °C for 6 h. The product was ground in a mortar and heated in a box furnace at 3 °C/min ramping rate to 700 °C with a 12 h dwell time under ambient air and naturally (furnace) cooled to room temperature to obtain the target spinel. Each precursor was mixed in ethanol in a 1:1 molar ratio with $Li_2CO_3$ (3% excess, Sigma Aldrich, 99%) using a Retsch PM 200 planetary ball mill at 250 rpm for 12 h and dried at 70 °C. The dried mixture was hand-mixed in a mortar for 10 minutes with KCl (Sigma Aldrich, 99%) in a 1:3 precursor : KCl weight ratio, and pelletized. The pellet was heated in a tube furnace under Ar atmosphere at 10 °C/min to 1000 °C with a 5 min dwell time followed by natural (furnace) cooling. Next, it was manually ground in a mortar and washed with deionized water twice and ethanol once using an Allegra X-30R centrifuge equipped with a C0650 rotor at 8500 rpm. The obtained powder was dried at 70 °C under vacuum for 12 h and transferred into an Ar-filled glovebox. To make the $Li_{1.2}Ni_{0.2}Mn_{0.6}O_2$ reference material directly comparable with the new compounds, it was synthesized using the same route. The Ni source to synthesize the $LiNi_{0.5}Mn_{1.5}O_4$ spinel precursor was $(CH_3COO)_2Ni·4H_2O$ (Sigma Aldrich, 98%). The only difference in the synthesis parameters was that the final heating for this compound at 1000 °C was conducted under ambient air.

## Electrochemistry

All powders used for the electrode preparation were in the as-synthesized form, without any additional processing. Cathode film preparation and coin cell assembly were conducted in an Ar-filled glovebox. The active material was hand-mixed in a mortar with Super C65 carbon black (Timcal) for 20 minutes, mixed with polytetrafluoroethylene binder (PTFE beads, Sigma Aldrich), and rolled into a thin film. The weight ratio of active material to carbon to binder was 7:2:1. Electrodes were punched to a diameter of 5/16 inch, with active material loading between 3 and 4 mg $cm^{-2}$. R2032 coin cells were assembled using a metallic Li anode (FMC), a glass microfiber separator (Whatman), and 100 μl of liquid electrolyte (Sigma Aldrich): 1 M $LiPF_6$ in a 1:1 volume ratio of ethylene carbonate (EC) and dimethyl carbonate (DMC). Cells were allowed to rest for a minimum of 6 h prior to testing. All electrochemical measurements were carried out using an Arbin battery cycler at 30 °C, except for the pulsing activation protocol, which was done at 50 °C. The pulsing protocol involves a $1^{st}$ charge to 4.8 V at 20 mA $g^{-1}$ and subsequent cycling in a confined voltage window (3.0-4.8 V or 3.0-4.5 V) in constant current mode (CC, 1 A $g^{-1}$) followed by constant voltage mode (CV, held until the current drops down to 50 mA $g^{-1}$). Galvanostatic intermittent titration technique (GITT) measurements were conducted between 2.0 and 4.8 V, applying a current of 20 mA $g^{-1}$ for 30 minutes (corresponding to a 10 mAh $g^{-1}$ step), followed by a 6 h relaxation period. Prior to GITT, the pristine sample was (1) charged to 4.8 V and discharged to 2.0 V or (2) pulsed between 3.0-4.8 V. For ex-situ characterization, cells were charged or discharged to the desired state at 20 mA $g^{-1}$, held at constant voltage for 6 h, and then disassembled inside an Ar-filled glovebox and rinsed with diethyl carbonate (DEC). For ex-situ XRD measurements specifically, electrodes were prepared using polyvinylidene fluoride (PVDF, Kureha 9300) rather than PTFE as the binder, since the PTFE reflection overlaps with one of the peaks of interest. The hand-mixed active material and carbon were added to a 5 wt% PVDF solution in N-Methyl-2-pyrrolidone (NMP, Sigma Aldrich, 99.9%) solvent, homogenized using a Thinky mixer at 1500 rpm for 15 minutes, and cast onto an Al foil using the doctor-blade method. The electrodes were dried in a vacuum oven at 110 °C followed by calendaring. Discs of 12 mm diameter were punched and used for cell assembly. A high loading of 8-9 mg $cm^{-2}$ was used to enable peeling the electrode off the Al foil after cell disassembly.

## Characterization

Synchrotron X-ray diffraction (XRD) measurements were conducted in transmission geometry using beamline ID31 at the European Synchrotron Radiation Facility (wavelength of 0.16520 Å) and beamline 11-BM at the Advanced Photon Source (APS), Argonne National Laboratory (wavelength of 0.46865 Å). The samples were loaded into (1) cylindrical slots held between polyimide tape windows (ID31) or (2) polyimide tape capillaries (11-BM) and sealed inside an Ar-filled glovebox to avoid air exposure. Data integration was performed using the pyFAI or GSAS-II[61] software. Empty polyimide windows/capillaries were measured and used for background subtraction. NIST SRM 660b ($LaB_6$) was used for calibrating geometry and determining instrumental profiles. The data were plotted in Q space with the measurement range of 0.6-9.8 $Å^{-1}$ at ID31 and 0.7-5.8 $Å^{-1}$ at 11-BM. Rietveld refinements were performed using the TOPAS software. For selected transformed samples, a model with selective peak broadening was applied, based on the previous publications on DRX[62] and δ-DRX[33,34] cathodes. To estimate the domain coherence length via the Scherrer equation, the broadening factor was applied to the selected peaks, assuming a shape factor of 0.9. More details about the model used for refinements can be found in Supplementary Note 3. Supplementary powder XRD measurements were carried out using a benchtop diffractometer Malvern Panalytical Aeris Mineral Edition with Cu K$\alpha$ radiation in the 0.7-6.7 $Å^{-1}$ range. Scanning electron microscopy (SEM) with energy-dispersive X-ray spectroscopy (EDS) measurements were taken using a Thermo Fisher Phenom XL G2 system and a Scios 2 DualBeam microscope equipped with an Oxford EDS detector. Chemical compositions were measured using inductively coupled plasma mass spectrometry (ICP-MS; Agilent 7900; Lawrence Berkeley National Laboratory). Around 2 mg of powder sample and 40 mg ammonium sulfate were added to a 10 ml flask, followed by adding 4 ml concentrated sulfuric acid. After complete dissolution, the solution was diluted with deionized (DI) water and 2% nitric acid solution to a final concentration of approximately 500 ppb. The calibration curve was generated using standard solutions with 5 different concentrations ranging from 1 ppb to 1000 ppb. Linear fitting was applied.

## Transmission electron microscopy sample preparation

Pristine active material powder or thin cathode films (PTFE binder) were used for transmission electron microscopy (TEM) studies. A thin lamella suitable for TEM analysis was prepared using a Helios G4 UX dual-beam focused ion beam (FIB) instrument. The lamella was thinned down to ∼1 μm using a gallium-ion beam with a 30 kV accelerating voltage and a 0.75 nA current. The sample was prepared in form of a window to preserve the integrity of the TEM lamella. The window was achieved by progressively thinning away while slowly increasing the sample tilt angle starting at 52°. The thinning was performed alternating both sides of the lamella. To prevent ion beam damage, subsequent thinning to ∼500 nm was performed using an 8 kV accelerating voltage and a 0.15 nA current, followed by thinning to ∼100 nm thickness using a 5 kV accelerating voltage. To remove the amorphous layer and further thin the sample, the voltage was dropped to a 2 kV beam, followed by final polishing at 1 kV.

## Electron energy loss spectroscopy acquisition

Spectrum imaging was performed on the TEAM I microscope housed at the National Center for Electron Microscopy (Berkeley Lab) operated at 300 kV, with an indicated probe convergence semi-angle of 30 mrad, camera length of 320 mm, and an EELS collection semi-angle of 82 mrad. Low-loss and core-loss spectra were acquired simultaneously (dual-EELS) at each probe position with a dispersion of 0.15 eV per channel and 1,914 channels per spectrum, giving a low-loss window of approximately −30 to 257 eV and a core-loss window of approximately 470 to 757 eV, the latter covering the O K, Cr $L_{2,3}$ and Mn $L_{2,3}$ edges. The spectrum image analyzed here comprises 70 × 70 probe positions at a step size of 2.543 nm, corresponding to a field of view of approximately 178 × 178 nm, and was recorded together with a simultaneous annular dark-field (ADF) signal and a 1,024 × 1,024 ADF survey image.

## Electron energy loss spectroscopy oxidation state analysis

The EELS oxidation state analysis was carried out using the Hyperspy 2.4.0[63] and eXSpy 0.3.2 analysis packages. The energy axis was calibrated by sub-pixel zero-loss peak (ZLP) alignment of the low-loss signal, and the same shift was applied to the core-loss signal. Relative thickness ($t/\lambda$) was estimated by the log-ratio method (3.0 eV ZLP threshold). X-ray spikes were removed using a derivative-histogram threshold with 20 counts. Plural scattering was then removed by Fourier-ratio deconvolution with the same 3.0 eV ZLP boundary without extrapolation. The data were denoised by singular value decomposition (signal-axis centered) and reconstructed from the 5 components. Residual per-pixel energy drift was corrected by cross-correlation alignment over the Mn $L_3$ onset (637.0–650.0 eV). After this correction, a power-law background fitted over 615–637 eV was subtracted. A two-arctangent continuum step was then subtracted, $S(E) = (2/3)\ a(E; 641.5\ \text{eV}, 1.0\ \text{eV}) + (1/3)\ a(E; 652.0\ \text{eV}, 1.0\ \text{eV})$, where $a(E; E_0, w) = 1/2 + (1/\pi)\arctan[(E - E_0)/w]$. This followed the analysis methods developed in refs. [64,65]. Post two-arctangent continuum step subtraction, $L_3$ and $L_2$ intensities were integrated over 637.5–645.5 eV and 648.0–656.0 eV, and the $L_3/L_2$ratio was computed for each pixel. Ratios were not converted to absolute valence thus only the $L_3/L_2$ are reported and are compared in relative terms. Local spatial clustering of the ratio map (Supplementary Fig. 4) was assessed with local Moran's I (esda, libpysal; $k = 16$ nearest neighbors on pixel grid coordinates, row-standardized weights, conditional permutation, $P < 0.05$), with a randomly permuted copy of the ratio values on the same coordinates and weights as a false-positive control.

## Compositional mapping from electron energy loss spectroscopy

Compositional maps were extracted from the spectrum image using the EELS Analysis "Compositional Mapping" routines in Gatan DigitalMicrograph (Gatan Microscopy Suite, v3.62; Gatan Inc., Pleasanton, CA, USA). Maps of the O K (onset 532 eV), Cr $L_{2,3}$ (575 eV) and Mn $L_{2,3}$ (640 eV) edges were generated from a single multiple linear least-squares (MLLS) model fitted over the energy range 481.7–752.9 eV. The oxygen map was obtained using a power-law background together with a signal integration window of 220.9 eV width starting at the O K onset (532–752.9 eV). Because the Cr $L_{2,3}$ edge is superimposed on the extended O K signal, the Cr map was computed using the previously determined O K edge shape as an overlap model in addition to the power-law background, with a signal integration width of 152.6 eV (575–727.6 eV). Likewise, the Mn $L_{2,3}$ map was computed with the Cr $L_{2,3}$ edge included as an overlap model on top of the background and O K contributions, using a signal integration width of 72.6 eV (640–712.6 eV). Elemental ratios were obtained from the integrated signals using the Hartree–Slater partial ionization cross-sections implemented in the software, with the convergence and collection semi-angles and accelerating voltage set to the experimental values.

## Four-Dimensional STEM acquisition

Four-dimensional scanning transmission electron microscopy (4D-STEM) data were acquired at 300 kV with a convergence semi-angle of 30 mrad on the TEAM I microscope, housed at the National Center for Electron Microscopy, Berkeley Lab equipped with a DECTRIS ARINA direct-electron detector using a dwell time of 200 µs and camera length of 115 mm. Under these conditions the beam dose was ~1.4 x $10^5$ $e^-/Å^2$. Since no visible changes to the material was observed during the acquisition of EELS and STEM-HAADF at this dose conditions in this work and the previous works[66–68], we assume this electron dose does not result in the beam damage to the material. A 150 × 150 probe-position raster with a real-space step of 0.498 Å was analyzed; diffraction patterns were binned by a factor of two in both reciprocal-space dimensions, giving a 150 × 150 × 96 × 96 dataset. Reciprocal-space calibration was obtained by fitting the bright-field disk in the position-averaged convergent-beam electron diffraction (PACBED) pattern and equating the fitted disk radius to the 30 mrad convergence semi-angle, yielding the angular sampling used for all subsequent reconstructions.

## Ptychography reconstruction setup

All ptychography reconstructions was carried out using the quantEM code[69,70]. Prior to iterative reconstruction, the dataset was processed with direct (single-step) ptychographic methods to establish the scan–detector rotation and the residual probe aberrations. The real-space/reciprocal-space rotation was initialized at $-169°$, and single-sideband (SSB), parallax and integrated center-of-mass (iCOM) reconstructions were computed on GPU with a maximum batch size of 64. SSB transfer was band-limited with a Butterworth filter (order 8) between q_highpass = 0.05 $\alpha/\lambda$ and q_lowpass = 0.8 $\alpha/\lambda$, where $\alpha$ is the convergence semi-angle and $\lambda$ the electron wavelength.

Hyperparameters were then refined in two stages. First, low-order aberrations and the rotation angle were fitted from the virtual bright-field (vBF) image stack by multiscale cross-correlation: the stack was aligned to its own mean over a coarse-to-fine sequence of binning factors (3, 2, 1) using DFT-upsampled cross-correlation (upsampling factor 4), with the inter-image shifts constrained at each scale to the shift field predicted by a physical aberration model, and defocus (C10) was recovered by least-squares fitting of the converged shift field.

Second, the aberration coefficients were refined by Bayesian optimization using Optuna[71] with a tree-structured Parzen estimator (TPE) sampler, with the rotation locked at $-169°$. At each trial a parallax reconstruction was computed with the trial aberrations, and the objective minimized was the variance of the aberration-corrected vBF image stack about its stack mean which is a sharpness criterion that is minimized when all bright-field tilt-shifted images are brought into mutual registration. A search over defocus (C10 $\in [-25, 100]$ Å, 30 trials) resulted the optimized defocus to be C10 = 65.9 Å. This value was carried forward as the initial probe aberration for all iterative reconstructions. SSB, parallax and iCOM images reconstructed with the optimized parameters were compared directly, together with their Fourier transforms, to verify information transfer to the highest recoverable spatial frequency.

## Iterative mixed-state ptychography reconstruction

For all iterative reconstruction the 4D dataset was preprocessed the same way. The center of mass of each diffraction pattern was computed and fitted with a plane, the scan–detector rotation was forced to $-169°$ with no transpose, and diffraction intensities were normalized. All iterative reconstructions were mixed state, using five mutually orthogonal probe modes to account for partial spatial and temporal coherence and residual probe structure[72]. The object was complex-valued and single-slice, padded by 64 px in each direction to prevent clipping at the edges of the illuminated field of view. The probe was initialized from the 300 kV, 30 mrad aperture function carrying the optimized defocus C10 = 65.9 Å determined by direct ptychography. Updates were performed by gradient descent on GPU with an object learning rate of 0.005 and a probe learning rate of 0.001. Object and probe were refined over three successive blocks, each continuing from the state reached by the previous one:

1. 30 iterations with joint object and probe update, batch size 32;
2. 50 iterations with joint object and probe update, batch size 64;
3. 50 iterations with the probe optimizer removed, refining the object alone against the fixed five-mode probe, batch size 128.

Throughout the iterative reconstruction a field-of-view mask was applied to the object, and the probe modes were re-centered and re-orthogonalized at every update to flatten the illumination and prevent the modes from collapsing onto one another. The converged mixed-state reconstruction was then regularized with a deep image prior (DIP), in which the object is reparametrized as the output of a convolutional neural network rather than as free pixels[73]. The network was pre-trained for 1,000 iterations to reproduce the pixelated mixed-state object, after which the DIP object was refined against the measured diffraction patterns for 50 iterations with the probe held fixed (batch size 128, plateau learning-rate scheduler), subject to the same field-of-view, probe-centering and probe-orthogonalization constraints.

## Deep generative prior regularization of the multislice object

The converged multislice object was further regularized with a deep image prior as described by McCray *et al.*[73]. Because a plain L2 pre-training is dominated by the object amplitude, pre-training was split in two: the probe was first pre-trained for 4,000 iterations through the DIP wrapper with object pre-training disabled, after which the network was pre-trained to reproduce the pixelated multislice object for 16,000 iterations using an amplitude/phase-weighted (combined_l2) loss with the AdamW optimizer (learning rate $1 \times 10^{-5}$) and a plateau scheduler (reduction factor 0.5), with reconstruction constraints disabled.

The DIP object and probe were then co-refined against the measured diffraction patterns in three successive blocks, all with joint object and probe update:

1. 50 iterations at learning rates of $5 \times 10^{-5}$ for both object and probe, batch size 64.
2. 200 iterations at learning rates of $1 \times 10^{-4}$ for both object and probe;
3. 100 iterations at learning rates of $5 \times 10^{-5}$ for both object and probe, batch size 128.

The learning rates are reduced relative to the pixelated reconstruction because the object is parameterized by the network weights rather than by free pixels. A field-of-view object mask and probe re-centering and orthogonalization constraints were applied throughout. The final loss was $1.27 \times 10^{3}$, and the DIP and pixelated multislice objects were compared slice-by-slice to confirm that regularization suppressed background noise without altering the recovered atomic-column positions.

## Iterative multislice ptychography reconstruction

To recover the depth-dependent structure of the specimen, a multislice object was reconstructed from the same preprocessed dataset, comprising 8 slices of 35 Å each for a total reconstructed thickness of 280 Å. The multislice reconstruction retained the five-mode mixed-state probe, the optimized defocus (C10 = 65.9 Å) and the 64 px object padding, and used an object learning rate of 0.005, a probe learning rate of 0.001 and a plateau learning-rate scheduler (reduction factor 0.5) throughout. Refinement proceeded in two successive blocks, each continuing from the previous state:

1. 150 iterations with joint probe and object update with a batch size of 64.
2. A final block of 100 iterations with the probe optimizer removed, refining the object alone at a batch size of 128.

A field-of-view mask was applied to the object, and the probe modes were re-centered and re-orthogonalized at every update. The final data-consistency loss was $1.34 \times 10^3$.

Adequacy of the slice sampling was verified with a per-slice depth profile, in which the mean-subtracted absolute phase summed over each slice and the per-slice phase standard deviation were plotted against depth; the specimen was taken to be correctly bracketed by the slicing when the terminal slices carried markedly reduced structural content relative to the interior slices.

## Hard X-ray absorption spectroscopy

Hard X-ray absorption spectroscopy (hXAS) measurements were conducted at the 7-BM Quick X-ray Absorption and Scattering beamline (Brookhaven National Laboratory) and at beamline 2-2 of the Stanford Synchrotron Radiation Lightsource (SSRL) at the SLAC National Accelerator Laboratory. Mn and Cr K-edges were probed. At beamline 7-BM, the spectra were measured in transmission mode using a Si(111) monochromator. At beamline 2-2, the measurements were done in transmission mode using ionization chambers and a passivated implanted planar silicon (PIPS) detector, respectively. For energy calibration, reference metal foils corresponding to each element were measured concurrently with the samples. Samples were sealed in polyimide tape inside an Ar-filled glovebox prior to measurements. Spectral processing, including calibration and normalization, was carried out using the Athena software package[74]. For the extended X-ray absorption fine structure (EXAFS) analysis, the background was subtracted using the built-in Autobk algorithm, with $R_{bkg}$ fixed at 0.95. Spectra were then transformed from energy to k-space, followed by Fourier transformation into R-space, with all reported spectra $k^2$-weighted. Because no phase correction was applied, the apparent distances in R-space are expected to be shorter than the true bond distances by approximately 0.3-0.4 Å[52].

## Soft X-ray spectroscopy: resonant inelastic X-ray scattering

Resonant inelastic X-ray scattering (RIXS) at the O K-edge as well as the Cr and Mn $L_3$-edges was measured at the iRIXS endstation, beamline 8.0.1, at the Advanced Light Source, Lawrence Berkeley National Laboratory. Two distinct detectors, high-resolution (hr-RIXS) and high-throughput (ht-RIXS), were employed to acquire RIXS spectra. The hr-RIXS detector was employed for O-K mapping of RIXS (mRIXS) spectra, whereas the ht-RIXS detector was utilized for Cr-$L_3$ and Mn-$L_3$ mRIXS-inverse partial fluorescence yield (iPFY) spectra. A custom-made transfer kit was used to transfer the samples from an Ar-filled glovebox to the measurement chamber to avoid air exposure. The O-K RIXS spectra were continuously scanned through the region of interest with an excitation energy step size of 0.2 eV and a dwelling time of 90 s. Cr and Mn $L_3$-edge RIXS spectra were continuously scanned through the region of interest with an excitation energy step size of 0.2 eV and a dwelling time of 60 s. To minimize beam damage, the specimen was repeatedly moved up and down by 0.5 mm during measurement, and it was confirmed that the spectrum was well averaged. The collected spectra were converted into 2D RIXS maps as functions of emission and excitation energies. Further processing, including normalization, cosmic ray removal, etc., was conducted for the 2D maps as described in previous work[75]. To avoid the distortion from O K-edge emission to Cr and Mn $L_3$-edges spectra, the mRIXS-(i)PFY mode was used[76]. O K-edge emission lines were selectively extracted from the transition metal $L_3$-edge mRIXS spectra and plotted as a function of excitation energy. The inversion of the plot corresponds to the soft XAS spectra of pure bulk without distortion, named inverse partial fluorescence yield (iPFY)[75].

## Density functional theory calculations

Density functional theory (DFT) calculations were performed using the Vienna Ab-Initio Software Package (VASP)[77] within the projector augmented wave (PAW) formalism[78]. We used the $r^2$SCAN functional[79] for structural relaxations, and all calculations were spin-polarized with a plane wave cutoff energy of 680 eV. Electronic and ionic optimization convergence criteria for the $r^2$SCAN structural relaxations were set to $10^{-5}$ eV and 0.02 eV/Å, respectively. The k-point density was set to 1500 per reciprocal atom for all calculations. The Hubbard-U correction[80] was employed for the Mn 3*d* states (U = 1.8 eV) to avoid the DFT self-interaction error. We did not apply the Hubbard-U correction for Cr 3*d* states, as the plain $r^2$SCAN describes well the oxidation of Cr oxides[80]. Different $Li^+/Cr^{3+}/Mn^{3+}/Mn^{4+}$ cation configurations are enumerated based on the Ewald energy and all configurations are relaxed by DFT. Only ferromagnetic ordering is considered.

## Acknowledgements

This work was supported by the Assistant Secretary for Energy Efficiency and Renewable Energy, Vehicle Technologies Office, of the U.S. Department of Energy under Contract No. DE-AC02-05CH11231, under the Advanced Battery Materials Research (BMR) Program.

Work at the Molecular Foundry was supported by the Office of Science, Office of Basic Energy Sciences, of the U.S. Department of Energy under Contract No. DE-AC02-05CH11231, under user proposal numbers MFP-8834 and MFP-9534.

The Advanced Light Source, where soft X-ray spectroscopies were measured, is supported by the Director, Office of Science, Office of Basic Energy Sciences, of the U.S. Department of Energy under contract no. DE-AC02-05CH11231.

The hard X-ray spectroscopy was measured at the 7-BM Quick X-ray Absorption and Scattering beamline of the National Synchrotron Light Source II, a U.S. Department of Energy (DOE) Office of Science User Facility operated for the DOE Office of Science by Brookhaven National Laboratory under Contract No. DE-SC0012704 and at the beamline 2-2 of the Stanford

Synchrotron Radiation Lightsource (SSRL) at the SLAC National Accelerator Laboratory supported by the U.S. Department of Energy, Office of Science, Office of Basic Energy Sciences under Contract No. DE-AC02-76SF00515.

We acknowledge the European Synchrotron Radiation Facility (ESRF) for provision of synchrotron radiation facilities and Momentum Transfer for facilitating the X-ray diffraction measurements. Jakub Drnec is thanked for assistance and support in using beamline ID31. The measurement setup was developed with funding from the European Union’s Horizon 2020 research and innovation program under the STREAMLINE project (grant agreement ID 870313).

## Author Contributions

M.M. conceived and planned the project with T.P.M., T.H., and G.C. M.M. synthesized all compounds and characterized them (XRD, electrochemistry) with the help of T.H., S.W., and E.L. T.P.M. designed and planned the electron microscopy characterization workflows. T.P.M. and L.P.M. prepared the TEM samples and performed the TEM measurements. T.P.M. performed the ptychography reconstruction with input from S.M.R. C.O. verified the analysis and microscopy methods. G.H.L. and W.Y. acquired and analyzed soft X-ray spectroscopy data. M.M., T.H., L.M., O.J.M., and J.N.W. acquired and analyzed hard XAS data. Z.L. performed density functional theory calculations and analyzed the data. G.C. supervised the project. The manuscript was written by M.M., T.P.M., and G.C. and revised by all authors. All authors contributed to discussions.

## Correspondence

Correspondence should be address to Gerbrand Ceder (gceder@berkeley.edu)

# Supplementary information

This file contains Supplementary Notes 1-6, Supplementary Figures 1-20, Supplementary Tables 1-6, and Supplementary References. Together, they provide details of the material synthesis, structural characterization, electrochemical performance and kinetics, redox mechanism analysis, the effects of voltage window and Cr/Mn composition on the structural transformation, and DFT calculations of phase stability. The file also contains Supplementary Video 1, showing the three-dimensional electron ptychography reconstruction of the SLX nanostructure.